\documentclass[%
 aip,
 amsmath,amssymb,
 reprint,%
]{revtex4-1}

\usepackage{graphicx}
\usepackage{dcolumn}
\usepackage{bm}
\usepackage{wasysym}
\usepackage[utf8]{inputenc}
\usepackage[T1]{fontenc}
\usepackage{mathptmx}
\usepackage{etoolbox}
\usepackage{xcolor}
\makeatletter
\def\@email#1#2{%
 \endgroup
 \patchcmd{\titleblock@produce}
  {\frontmatter@RRAPformat}
  {\frontmatter@RRAPformat{\produce@RRAP{*#1\href{mailto:#2}{#2}}}\frontmatter@RRAPformat}
  {}{}
}%
\makeatother
\begin{document}

\preprint{AIP/123-QED}
\title{Rayleigh–Taylor wavelength as the droplet-size scale for a liquid jet in subsonic and supersonic crossflow
}


\author{Ramana Kukkarasi}
\altaffiliation[Also at ]{CORIA-UMR 6614, Université de Rouen Normandie, CNRS, Saint-Étienne-du-Rouvray 76800, France}
\affiliation{Department of Mechanical Engineering, Indian Institute of Science, Bengaluru, India 560012}

\author{S. Deivandren}
\affiliation{Department of Aerospace Engineering, Indian Institute of Science, Bengaluru, India 560012}

\author{R.N. Govardhan}
 \email{rng@iisc.ac.in}
\affiliation{Department of Mechanical Engineering, Indian Institute of Science, Bengaluru, India 560012}

\date{\today}

\begin{abstract}
The breakup and atomization of a water jet ($D = 1$~mm) in crossflow are examined at Mach numbers $M_\infty = 0.2$, 0.5, 0.7 and 2.5 by varying only the crossflow velocity ($U_\infty = 65$--580~m/s), with the momentum flux ratio ($J = 9.7$), liquid and injector held fixed. Over this range the jet passes through bag, shear and catastrophic breakup, and in every regime Rayleigh--Taylor (RT) waves form on the windward surface. The wavelength scales with effective Weber number as $\lambda/D \propto We_{\mathrm{eff}}^{-1/2}$, consistent with crossflow-driven RT rather than Kelvin--Helmholtz instability; for $M_\infty = 2.5$, $We_{\mathrm{eff}}$ is based on post-shock velocity. The column breaks at $x_b/D \approx 8.5$ in all cases. For $M_\infty \geq 0.5$, fine droplets are stripped from the RT wave crests at the column edges, while corrugated clumps released at column breakup fragment through ligaments into large droplets that carry more than 90\% of the liquid volume. The global Sauter mean diameter ($\overline{SMD}$) decreases five-fold, from 140~$\mu$m to 25~$\mu$m, yet $\overline{SMD}/\lambda$ remains between 0.14 and 0.16 in all cases. The entire droplet size distribution also collapses when scaled by $\lambda$, with a peak near $d/\lambda \approx 0.12$. The collapsed distributions are described by a compound gamma distribution with fixed parameters, consistent with ligament-mediated fragmentation. Droplet size is therefore set by the RT wavelength at injection across all breakup regimes, in contrast to coaxial atomizers, where the governing scale arises from a Kelvin--Helmholtz instability. This allows far-field droplet size to be estimated from near-injector conditions in high-speed propulsion systems.
\end{abstract}

\maketitle

\begin{figure*}
\includegraphics[width=0.575\linewidth]{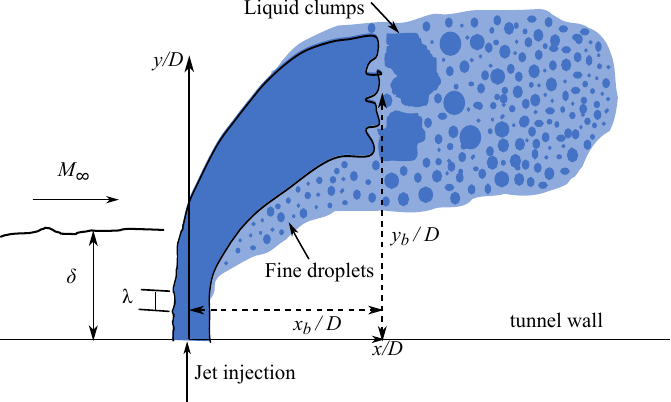}
\caption{Schematic of a liquid jet injected into a crossflow at $M_\infty$, showing surface waves of wavelength $\lambda$ near injection and large liquid clumps near the column breakup location. Fine droplets are generated by shear stripping of the RT wave crests of the liquid column at the lateral edges, and large droplets by ligament-mediated fragmentation of the liquid clumps.}
\label{fig:introduction schematic}
\end{figure*}

\section{\label{sec:Introduction}Introduction}
Liquid jets injected into a crossflow are central to fuel injection and mixing in ramjet and scramjet combustors, to gas turbine applications such as fuel injection in augmentors and premixers and wet compression, and to pollutant dispersion. The crossflow Mach number in these systems varies widely, from 0.2--0.7 in gas turbine engines to 1.7--2.5 in scramjet engines\cite{urzay2018supersonic}, and the breakup and spray characteristics of the jet vary accordingly. Jet breakup and spray structure have been reported over a large range of crossflow Weber number ($We_\infty$)\cite{wu1997breakup,wu1998spray,schetz1977penetration,sallam2004breakup,lin2004structures,li2016high,xiao2013large,xiao2016large,hashemi2025numerical,Medipati_Govardhan_Deivandran_Tropea_2025}, but $We_\infty$ is most often varied through the liquid properties\cite{mazallon1999primary,sallam2004breakup,becker2002breakup,lee2007primary} or the injector geometry\cite{wu1997breakup,schetz1977penetration,prakash2018liquid}. Systematic studies in which only the crossflow velocity is varied, from subsonic to supersonic conditions, with the liquid and injector fixed, remain scarce.

As sketched in Fig.~\ref{fig:introduction schematic}, the crossflow accelerates the jet and destabilizes its windward surface through the Rayleigh--Taylor (RT) instability\cite{mazallon1999primary,sallam2004breakup,varkevisser2024effect}. The surface waves grow and, together with momentum exchange with the crossflow, break the liquid column into highly corrugated clumps at the column (primary) breakup location\cite{wu1997breakup,lee2007primary,li2016high}. Droplets then arise from two events. Shear stripping of the lateral edges of the column below the breakup location produces fine droplets, a process known as surface breakup. The clumps detached from the column, also termed ligaments\cite{wu1997breakup}, fragment further and produce larger droplets. Surface breakup has been studied extensively\cite{sallam2004breakup,xiao2013large,behzad2016surface}, whereas the formation of large droplets from clump fragmentation near and beyond the column breakup location has received far less attention; Wu et al.\cite{wu1997breakup}, Behzad et al.\cite{behzad2016surface} and Li \& Soteriou\cite{li2016high} identified these events but did not characterize the resulting droplets. Large droplets produced by ligament breakup, with droplet Weber number $We_d$ above a critical value of about 12, undergo secondary atomization and yield smaller droplets farther downstream\cite{hanson1963shock}.

Simpler configurations offer a framework for these breakup processes. Drop breakup in a gas stream spans bag to catastrophic breakup with increasing $We_\infty$\cite{hanson1963shock,nicholls1969aerodynamic,pilch1987use,liu1997analysis,joseph1999breakup}; the drop flattens, instability waves develop on its windward surface\cite{joseph1999breakup,sharma2021shock}, and the resulting fragment sizes depend on the breakup time scale and velocity history\cite{hsiang1992near,pilch1987use}, with multiscale breakup events reported at moderate and extreme conditions\cite{jackiw2021aerodynamic,sharma2021shock,rao2025secondary}. For liquid sheets\cite{kooij2018determines,varkevisser2024effect} and coaxial jets\cite{singh2020instability,shinjo2010simulation}, droplet formation is described through ligament-mediated breakup, using both hydrodynamic instability\cite{varga2003initial,marmottant2004spray} and turbulent cascade\cite{wang2008similarity,rimbert2011crossover} approaches. In coaxial jets, surface waves protrude into the gas stream as liquid tongues that fragment into droplets\cite{varga2003initial,marmottant2004spray}, the ligament characteristics set the droplet size\cite{kooij2018determines}, and the droplet size scales with the surface wavelength $\lambda$\cite{varga2003initial,marmottant2004spray,singh2020instability}. An equivalent description linking the initial instability scale to the downstream droplet statistics is not available for a jet in crossflow, particularly at the high-subsonic and supersonic conditions relevant to high-speed propulsion\cite{urzay2018supersonic}.

Our earlier work examined jets in supersonic crossflow at a single Mach number, addressing self-induced jet oscillations\cite{medipati2023liquid} and elliptic injectors\cite{Medipati_Govardhan_Deivandran_Tropea_2025}. Here, we vary the crossflow Mach number from $M_\infty=0.2$ to $2.5$ by solely varying the crossflow velocity at fixed $J=9.7$, liquid, and orifice, so that the jet passes through all breakup regimes, and we follow the process from the surface waves at injection to the droplet size and velocity statistics far downstream. Pulsed laser shadowgraphy is used for the jet breakup morphology, and particle/droplet image analysis (PDIA) for the droplet formation and statistics. The study addresses three questions: how the breakup morphology and droplet-generating events change with $M_\infty$; how droplets form between the column breakup location and the far field; and whether a single jet length scale governs the droplet size across subsonic and supersonic crossflows.

Section~\ref{sec:methodology} describes the facility, test conditions and measurement techniques. Section~\ref{sec:primary breakup morphology} presents the breakup morphologies and Sec.~\ref{sec:instabilities} the surface wavelength and column breakup location. Section~\ref{sec:sub-secondary breakup processes} describes droplet formation downstream of column breakup, and Sec.~\ref{sec:drop size and velocity} the droplet size and velocity statistics and their dependence on $\lambda$. Conclusions are given in Sec.~\ref{sec:conclusions}.

\section{Experimental details} \label{sec:methodology}
\subsection{Experimental facility, flow parameters and test conditions}\label{sec:experimental techniques and parameters}
\begin{figure*}
\includegraphics[width=\linewidth]{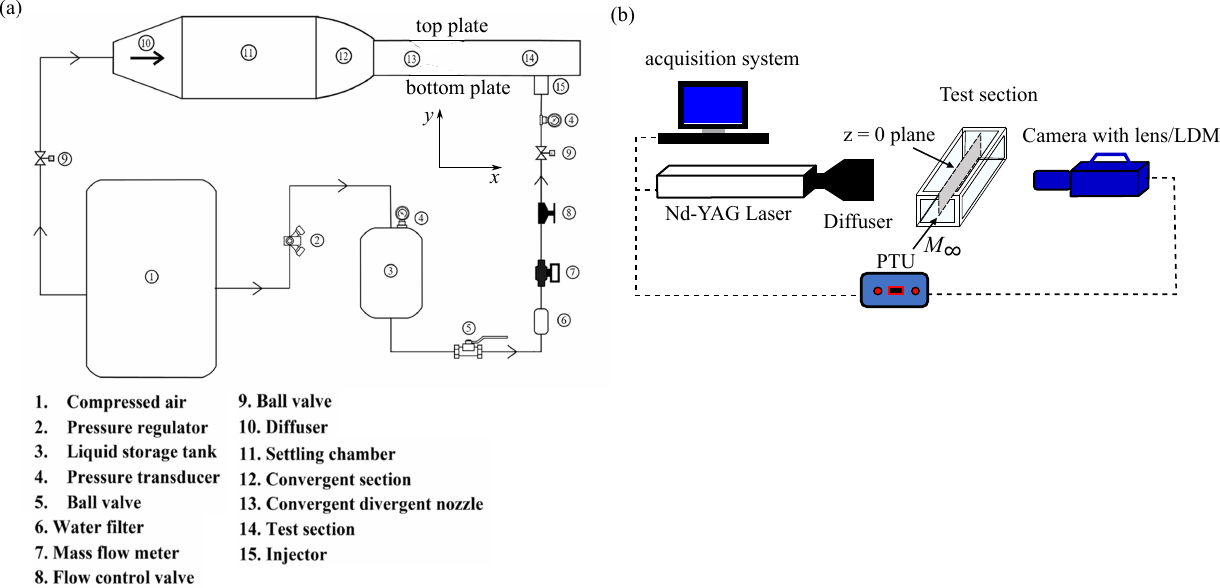}
\caption{Schematic of (a) the wind tunnel facility and liquid injection system and (b) the pulsed laser shadowgraphy and PDIA arrangement.}
\label{fig:tunnel schematic}
\end{figure*}

Experiments were carried out in an open-circuit blow-down wind tunnel (Fig.~\ref{fig:tunnel schematic}). The air passes through honeycombs and fine meshes ahead of the contraction to ensure low turbulence and a uniform flow in the test section, which measures 15 cm $\times$ 15 cm in cross section and 100 cm in length. The settling chamber stagnation pressure, which sets $M_\infty$, is held constant during each run by a closed-loop PID controller. The subsonic conditions ($M_\infty=0.2$, $0.5$ and $0.7$) are obtained with straight top and bottom plates, and $M_\infty=2.5$ with a converging--diverging nozzle (Fig.~\ref{fig:tunnel schematic}). The free-stream velocity and the boundary layer thickness $\delta$ at the injection location were measured by particle image velocimetry (PIV), and the free-stream turbulence intensity is below 2\% of $U_\infty$ for all cases.

Water is supplied from a 40 L pressurized tank through a wall-mounted circular orifice of diameter $D=1$ mm and length-to-diameter ratio 5. The water properties are $\rho_j=997$ kg/m$^3$, $\sigma=0.072$ N/m and $\mu_j=8.9\times10^{-4}$ Pa\,s at 25\,$^\circ$C.

The crossflow Mach number, momentum flux ratio and crossflow Weber number are
\begin{equation}\label{eq: crossflow Minf}
        M_\infty = \sqrt{\frac{2\Big[\left(\frac{P_0} {P_\infty}\right)^{\frac{\gamma-1}{\gamma}} - 1\Big]}{\gamma-1}},
\end{equation}
\begin{equation}\label{eq: momentum flux ratio}
    J = \frac{\rho_j {U^2_j}}{\rho_\infty {U^2_\infty}},
\end{equation}
\begin{equation}\label{eq: Weber number}
     We_\infty = \frac{\rho_\infty {U^2_\infty} D}{\sigma},
\end{equation}
where $P_0$ and $P_\infty$ are the stagnation and static pressures of the crossflow, $\gamma$ is the specific heat ratio, $\rho_\infty$ and $U_\infty$ are the crossflow density and velocity, and $\rho_j$ and $U_j$ are those of the jet. The test conditions are listed in Table~\ref{tab:experimetnal parameters}. The droplet measurements are made at $J=9.7$; the additional values of $J$ are used only for the column breakup measurements in Sec.~\ref{sec:instabilities}.

Holding $J$ fixed while increasing $U_\infty$ requires $U_j$ to increase from 6.5 to 38 m/s. The jet Reynolds number, the relative boundary layer thickness $\delta/D$ and the crossflow density therefore co-vary with $M_\infty$ (Table~\ref{tab:experimetnal parameters}), and the $M_\infty=2.5$ case additionally involves a bow shock (Appendix~\ref{sec:append effective weber}). The influence of $M_\infty$ is accordingly interpreted below through the crossflow velocity and the effective Weber number seen by the jet. For $M_\infty=2.5$, quantities based on the crossflow velocity ($We_{eff}$ and the abscissa of Fig.~\ref{fig:full spray mean dia and SMD}) use the mean post-shock velocity $\overline{U}\approx350$ m/s (Appendix~\ref{sec:append effective weber}), and the free-stream value $U_\infty=580$ m/s is used elsewhere.

\begin{table*}
		\caption{Flow parameters and test conditions. $Re_j=\rho_jU_jD/\mu_j$; $We_{eff}=\rho_{eff}U^2_{eff}D/\sigma$}
		\label{tab:experimetnal parameters}
        \begin{ruledtabular}
	\begin{tabular}{ccccccccc}
		$M_\infty$ & $U_\infty$ (m/s) & $We_\infty$ & $We_{eff}$ & $U_j$ (m/s) & $Re_j\times10^{3}$ & \textit{J} & \textit{D} (mm) & $\delta$ (mm) \\
		\hline
		0.2  & 65 & 61 & 61 & 6.5 & 7.3 & 9.7 & 1 & 23 \\
		0.5 & 160 & 403 & 403 & 10.4--16.8 & 11.7--18.8 & 3.7--9.7 & 1 & 19 \\
		0.7 & 215 & 743 & 743 & 14--22.8 & 15.7--25.6 & 3.7--9.7 & 1 & 18 \\
		2.5 & 580 & 2066 & 1720 & 23.5--38 & 26.4--42.6 & 3.7--9.7 & 1 & 8.8 \\
	\end{tabular}
    \end{ruledtabular}
\end{table*}
\subsection{Measurement techniques}\label{sec:measurement techniques}
Pulsed laser shadowgraphy (PLS) is used to image the jet breakup. A fluorescent diffuser is back-illuminated by a dual-cavity Nd:YAG laser (Litron, 200 mJ/pulse, 532 nm, 15 Hz), and images are recorded by a CCD camera (Imager SX, $2360\times1776$ pixels) synchronized through a programmable timing unit (PTU), as shown in Fig.~\ref{fig:tunnel schematic}(b). A Tokina 100 mm macro lens gives a field of view of 31 mm $\times$ 23 mm at 76.8 pixel/mm. All images are focused on the $z=0$ plane through the jet axis.

Droplet size and velocity are measured by PDIA, in which the macro lens is replaced by a long-distance microscope (Questar QM-100). Direct imaging resolves non-spherical droplets, ligaments and droplet clusters, and droplets as small as 5--7 $\mu$m\cite{sinha2015airblast}. The field of view is 1.8 mm $\times$ 1.4 mm at 1.3 pixel/$\mu$m. At each measurement station, 500 image pairs are recorded in dual-frame mode at 15 Hz, with an inter-frame time chosen for each $M_\infty$, and droplet velocities are obtained by particle tracking velocimetry (PTV) between the frames of each pair. Stations are spaced $5D$ apart in the wall-normal direction at each streamwise location. PDIA has been applied to a range of sprays\cite{kashdan2003two,kashdan2004two,kourmatzis2015characterization,singh2020instability} and to liquid jets in subsonic\cite{sinha2015airblast,prakash2018liquid} and supersonic\cite{medipati2023liquid} crossflow; in the latter case the droplet sizes agree with phase Doppler measurements in a similar configuration\cite{lin2004structures}. The size uncertainty, estimated following Sinha et al.\cite{sinha2015airblast}, is below 2 $\mu$m.

\section{Results and discussion}\label{sec: Results and discussion}
\begin{figure*}
\includegraphics[width=0.95\linewidth]{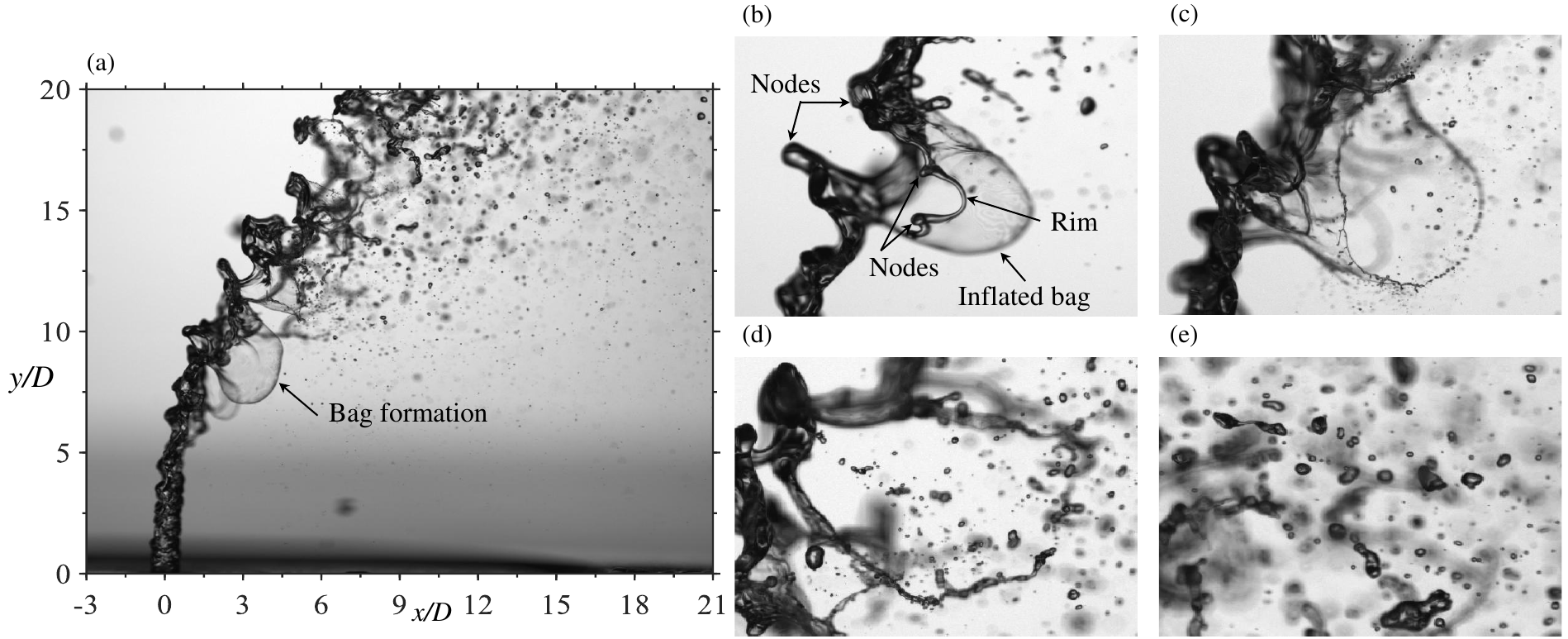}
\caption{(a) Jet breakup at $M_\infty = 0.2$ and $J = 9.7$, characterized by the formation and fragmentation of bags along the jet. (b) A typical bag, consisting of a thin inflated membrane, a rim and nodes along the rim. The bag fragments by (c) membrane rupture, (d) rim breakup and (e) node breakup. Images (c)--(e) are uncorrelated.}
\label{fig:Fig1_primary breakup for M0.2}
\end{figure*}
\begin{figure*}
\includegraphics[width=0.875\linewidth]{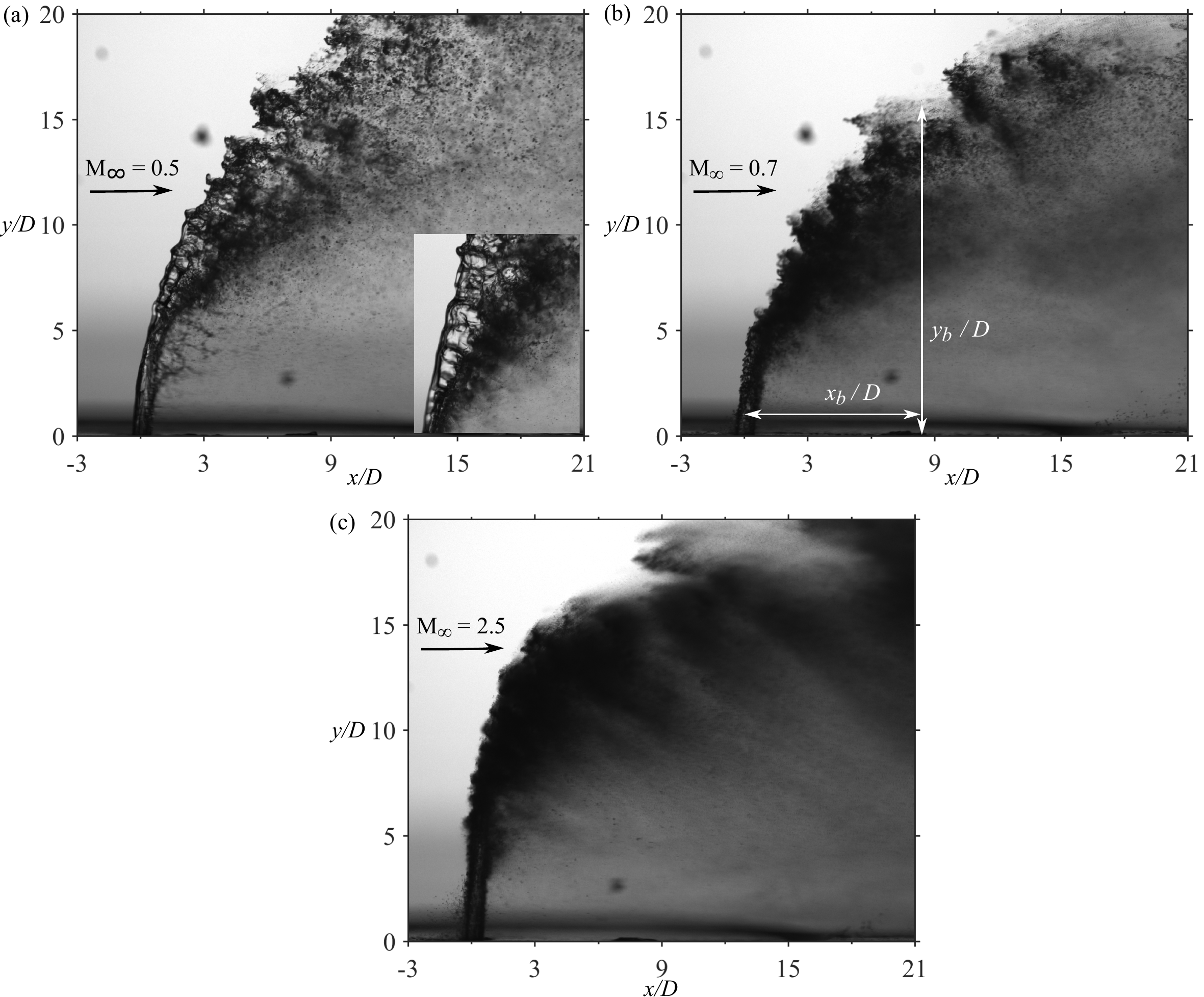}
\caption{Jet breakup at (a) $M_\infty = 0.5$, (b) $M_\infty = 0.7$ and (c) $M_\infty = 2.5$ at $J = 9.7$. Fine droplets are generated by shear stripping of the liquid column near injection, and large droplets by fragmentation of liquid clumps near and beyond the column breakup location. The inset of (a) shows holes connected by thin ligament bridges on the jet surface at $M_\infty=0.5$.}
\label{fig:Fig2_primary breakup for M0.5}
\end{figure*}
\subsection{Jet primary breakup morphology: Influence of $M_\infty$}\label{sec:primary breakup morphology}
\subsubsection{Jet breakup at $M_\infty=0.2$}
Figure~\ref{fig:Fig1_primary breakup for M0.2}(a) shows the jet at $M_\infty=0.2$, with the crossflow from left to right. Near injection ($y/D<7$), the column develops surface undulations along its windward edge, the primary instability waves\cite{singh2020instability}, through the RT instability. Their growth, together with flattening of the windward side, produces liquid bags in between wave crests, and the jet undergoes bag breakup\cite{ng2008bag,olyaei2020experimental,varkevisser2024effect}. Each bag consists of a thin membrane attached to a rim with nodes (Fig.~\ref{fig:Fig1_primary breakup for M0.2}b) and fragments by membrane rupture, rim breakup and node breakup\cite{jackiw2021aerodynamic} (Fig.~\ref{fig:Fig1_primary breakup for M0.2}c--e), yielding a wide range of droplet sizes. Unlike drop breakup, in which this sequence unfolds in time, here it is distributed continuously along the transverse direction of the jet. In this case, droplets arise from the bag breakup sequence alone; shear stripping of the lateral edges of the column is absent. However, a small fraction of the droplets generated by bag breakup ($y/D>10$) drift downward ($y/D\leq10$).

\subsubsection{Jet breakup at $M_\infty=0.5$}\label{sec:breakup at M0.5}
At $M_\infty=0.5$ the jet changes from bag breakup to shear breakup (Fig.~\ref{fig:Fig2_primary breakup for M0.5}a). Surface waves again develop on the windward edge, and the column disintegrates completely at $x/D\approx8$--$9$, the column breakup location\cite{hashemi2025numerical}. Droplets now arise from two breakup events: fine droplets stripped by crossflow shear from the windward RT wave crests\cite{xiao2013large,behzad2016surface} at the lateral edges of the column ($y/D<10$), a direct path, and larger droplets from fragmentation of corrugated clumps near and beyond the column breakup location ($y/D>10$, $x/D>8$), a progressive path. A further feature at this condition is a series of holes on the windward surface for $y/D<10$, connected by thin ligament bridges (inset of Fig.~\ref{fig:Fig2_primary breakup for M0.5}a). The resulting perforated sheet, or liquid web, resembles those reported for pressure-swirl atomizers\cite{sindayihebura2001pressure,chen2022droplet} and for thin sheets in a low-speed crossflow\cite{varkevisser2024effect}.

\subsubsection{Jet breakup at $M_\infty=0.7$}\label{sec:breakup at M0.7}
At $M_\infty=0.7$ the jet again undergoes shear breakup, but the liquid web is no longer present (Fig.~\ref{fig:Fig2_primary breakup for M0.5}b). Regular surface waves of shorter wavelength appear on the windward edge ($y/D<7$), the jet fluid detaches as large clumps ($x/D\approx9$, $y/D\approx15$), and the spray is denser than at $M_\infty=0.5$. Both droplet-generating events remain active, but clump fragmentation ($y/D>10$) now dominates over surface stripping. At both $M_\infty=0.5$ and $0.7$, a small fraction of droplets generated by clump breakup ($y/D>10$) drift downward ($y/D\leq10$) into the shear-stripping region as the jet bends in the crossflow direction (Fig.~\ref{fig:Fig2_primary breakup for M0.5}a,b). 

\subsubsection{Jet breakup at $M_\infty=2.5$}\label{sec:breakup at M2.5}
At $M_\infty=2.5$ the jet undergoes catastrophic breakup\cite{joseph1999breakup,varga2003initial,medipati2023liquid} (Fig.~\ref{fig:Fig2_primary breakup for M0.5}c), similar to that of a drop in supersonic flow\cite{joseph1999breakup} and of a coaxial jet in high-speed flow\cite{varga2003initial}. The windward surface waves have the shortest wavelength of all cases, and the jet deforms strongly and bends with the crossflow at a small transverse distance. A bow shock forms upstream of the jet\cite{medipati2023liquid,kukkarasi2023elevated} (Fig.~\ref{fig:shock beta}a), and the resulting pressure difference between the windward and leeward sides drives liquid into the shear-stripping region ($y/D<10$, $x/D<6$), producing a dense spray. Liquid clumps detach regularly from the spray edge, as at $M_\infty=0.5$ and $0.7$, but are considerably larger.

In summary, the breakup morphology spans bag breakup at $M_\infty=0.2$, shear breakup at $M_\infty=0.5$ and $0.7$, and catastrophic breakup at $M_\infty=2.5$. At $M_\infty=0.2$, droplets are produced only by bag fragmentation; for $M_\infty\geq0.5$, they are produced by shear stripping of the RT wave crests and by fragmentation of liquid clumps. The RT surface waves on the windward surface initiate the two breakup events, resulting in fine and large droplet generation, so the downstream droplet characteristics may depend on surface wavelength, $\lambda$. This is examined quantitatively in Sec.~\ref{sec:drop size and velocity}.

\begin{figure}
\includegraphics[width=\linewidth]{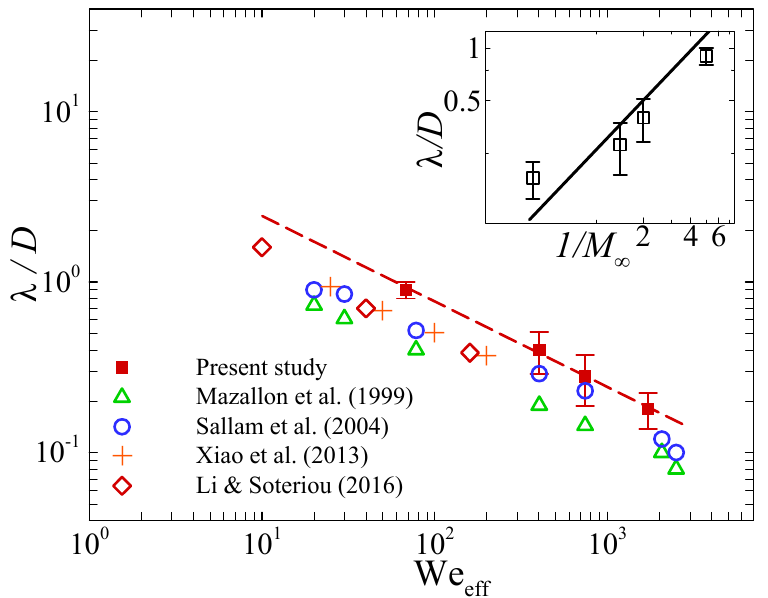}
\caption{Surface wavelength $\lambda/D$ ($\color{red}\blacksquare$; present study) against the effective crossflow Weber number, compared with Mazallon et al.\cite{mazallon1999primary} ($\color{green}\Delta$), Sallam et al.\cite{sallam2004breakup} ({\Large $\color{blue} \circ$}), Xiao et al.\cite{xiao2013large} ($\color{orange}+$) and Li \& Soteriou\cite{li2016high} ({\Large $\color{red} \diamond$}). The dashed red line is $\lambda/D\propto We^{-1/2}_{eff}$ trend line. Inset: $\lambda/D$ against $1/M_\infty$; the solid line indicates $\lambda/D\propto M_\infty^{-1}$ for the subsonic cases.}
\label{fig:wavelenth}
\end{figure}
\begin{figure*}
\includegraphics[width=0.975\linewidth]{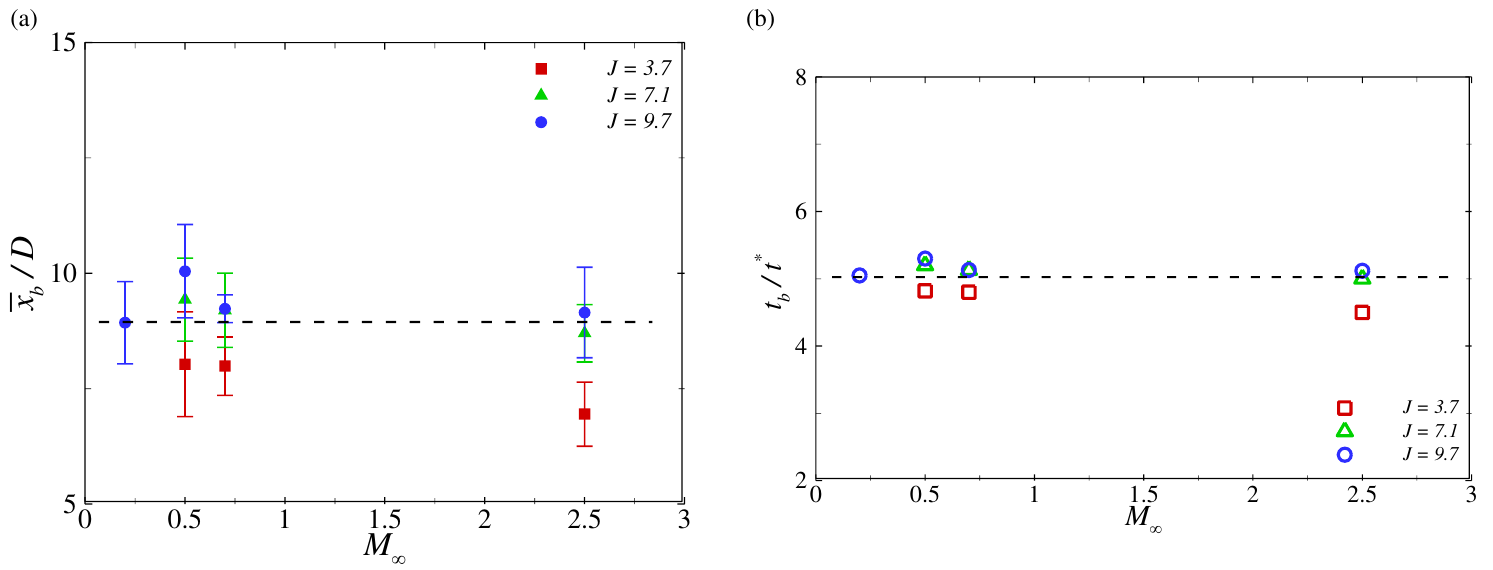}
\caption{(a) Mean streamwise column breakup distance $\overline{x_b}/D$ against $M_\infty$ for different $J$; the dashed line marks $\overline{x_b}/D=8.5$. (b) The same data expressed as a normalized breakup time $t_b/t^\star$ (Eqs.~\ref{eq:breakup time}--\ref{eq:breakup time characteristic}); the dashed line marks $t_b/t^\star=5$.}
\label{fig:breakup length and time}
\end{figure*}

\subsection{Surface instabilities, breakup distance and time}\label{sec:instabilities}
Surface waves form on the windward edge of the jet in all cases. The wavelength is measured within $y/D\leq7$ from 500 shadowgraph images per case following Singh et al.\cite{singh2020instability}, and the mean and standard deviation are shown in Fig.~\ref{fig:wavelenth}. $\lambda/D$ decreases with the effective Weber number, $We_{eff}$ ($We_{eff}$ is evaluated with the mean post-shock velocity for $M_\infty=2.5$, see Appendix~\ref{sec:append effective weber} \& Table~\ref{tab:experimetnal parameters}), following $\lambda/D\propto We_{eff}^{-1/2}$ and agreeing with previous literature measurements\cite{mazallon1999primary,xiao2013large,sallam2004breakup,li2016high}. For the subsonic cases, $We_{eff}=We_\infty$ (Table~\ref{tab:experimetnal parameters}). For an RT instability driven by the crossflow acceleration $a=2C_D\rho_\infty U_\infty^2/(\pi\rho_jD)$, the most unstable wavelength scales as $\sqrt{\sigma/\rho_j a}$\cite{chandrasekhar1961hydromagnetic,varga2003initial}, giving $\lambda/D\propto We_{eff}^{-1/2}$. Since $\rho_\infty$ varies little among the subsonic cases, this reduces to $\lambda\propto U_\infty^{-1}$. A Kelvin--Helmholtz instability would instead give $\lambda/D\propto U_\infty^{-2}$, which the present data do not follow. Further, the $\lambda/D$ variations against $1/M_\infty$ are shown in the inset of Fig.~\ref{fig:wavelenth}. The subsonic cases follow $\lambda/D\propto M_\infty^{-1}$ approximately, whereas the $M_\infty=2.5$ case lies above this trend, because $U_\infty$ is not proportional to $M_\infty$ in a blow-down facility and the bow shock reduces the velocity experienced by the jet. When the post-shock velocity is used, $\lambda\propto U_\infty^{-1}$ holds for all four cases (Fig.~\ref{fig:full spray mean dia and SMD}a). Unlike most earlier data, which were obtained by varying the liquid properties or injector size, the present values are obtained by varying the crossflow velocity alone, from subsonic to supersonic conditions, a range that spans the crossflow conditions of gas turbine and high-speed air-breathing engine sprays.  


\begin{figure*}
\includegraphics[width=0.975\linewidth]{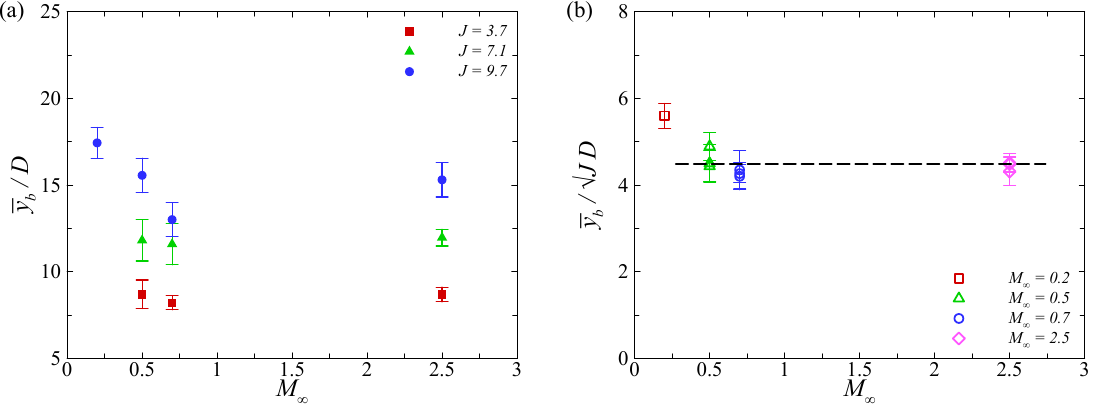}
\caption{(a) Mean transverse column breakup distance $\overline{y_b}/D$ against $M_\infty$ for different $J$. (b) $\overline{y_b}/D$ normalized by $\sqrt{J}$; the dashed line indicates the collapse in $\overline{y_b}/D$ with $M_\infty$ (excluding $M_\infty=0.2$).}
\label{fig:breakup length along y}
\end{figure*}

The streamwise and transverse distances of the column breakup location, $x_b$ and $y_b$\cite{wu1997breakup,sallam2004breakup}, are measured on each instantaneous image and averaged (Figs.~\ref{fig:breakup length and time}a and \ref{fig:breakup length along y}a). $\overline{x_b}/D$ increases weakly with $J$ but remains close to 8.5 for all $M_\infty$ (considering all data points), in agreement with the literature\cite{wu1997breakup,sallam2004breakup,lee2007primary,xiao2013large,hashemi2025numerical}. $\overline{y_b}/D$ increases markedly with $J$, as the faster jet penetrates further, and largely collapses when normalized by $\sqrt{J}\propto U_j$ (Fig.~\ref{fig:breakup length along y}b). Wu et al.\cite{wu1997breakup} and Li \& Soteriou\cite{li2016high} reported constant values of $\overline{y_b}/(D\sqrt{J})$ of 3.4 and 2.5, respectively. In the present data, $\overline{y_b}/(D\sqrt{J})\approx4.5$ (excluding $M_\infty=0.2$ data point). One possible cause is the change in boundary layer thickness at the injector (Table~\ref{tab:experimetnal parameters}), which alters the momentum seen by the jet near the wall\cite{muppidi2005study}; correlations that neglect this effect may account for the $\overline{y_b}/(D\sqrt{J})$ difference from the earlier values.
\begin{figure*}
\includegraphics[width=\linewidth]{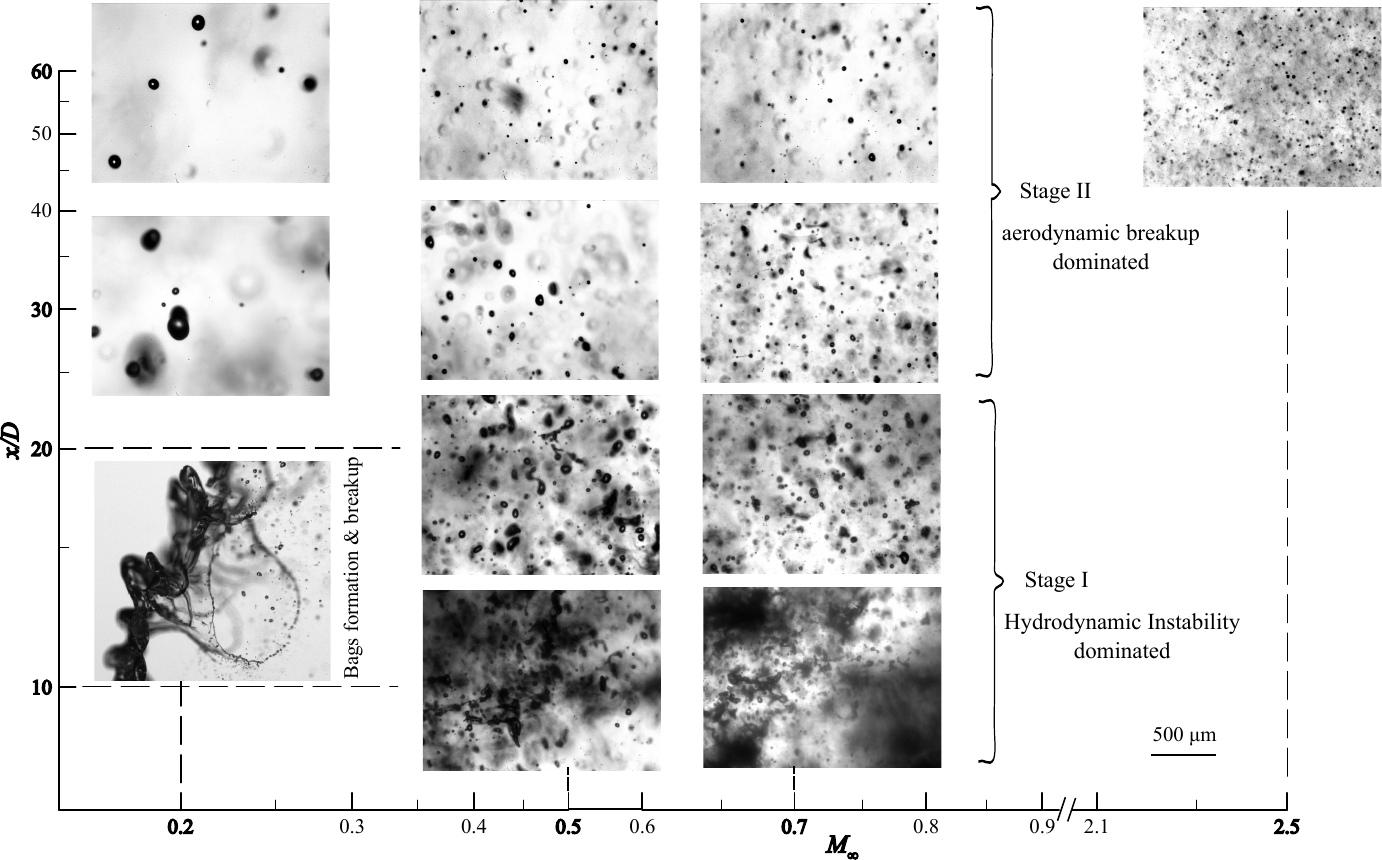}
\caption{PDIA images of droplet formation along the streamwise direction at $y/D=20$, near the transverse column breakup location, for $x/D = 10$, $20$, $30$ and $60$ (bottom to top) and each $M_\infty$ at $J=9.7$. The scale bar represents 500 $\mu$m.}
\label{fig:drop images}
\end{figure*}

The breakup time $t_b$\cite{hsiang1992near,wu1997breakup,Medipati_Govardhan_Deivandran_Tropea_2025} can be estimated from $\overline{x_b}$. Since $U_\infty\approx9\,U_j$ or more in all cases, the streamwise motion of the surface waves is governed by the crossflow\cite{wu1997breakup,Medipati_Govardhan_Deivandran_Tropea_2025}. Assuming zero initial streamwise velocity and uniform acceleration $a$,
\begin{equation}\label{eq:breakup time}
    t_b = \sqrt{\frac{2\overline{x_b}}{a}},
\end{equation}
which is normalized by the characteristic breakup time\cite{nicholls1969aerodynamic}
\begin{equation}\label{eq:breakup time characteristic}
    t^\star = \frac{D}{U_\infty}\sqrt{\frac{\rho_j}{\rho_\infty}}.
\end{equation}
Combining the two gives $t_b/t^\star=[\pi(\overline{x_b}/D)/C_D]^{1/2}$, so Fig.~\ref{fig:breakup length and time}(b) re-expresses Fig.~\ref{fig:breakup length and time}(a) rather than providing independent information. With $C_D$ taken from Gowen et al.\cite{gowen1953drag}, the measured $\overline{x_b}/D\approx8.5$ corresponds to $t_b/t^\star\approx5$, consistent with the breakup times reported for drops and jets in crossflow\cite{nicholls1969aerodynamic,hsiang1992near,wu1997breakup}. A near-constant $\overline{x_b}/D$ therefore implies that the column breaks up after a fixed number of characteristic times $t^\star$ over the whole range of $M_\infty$, and $\lambda$ rescales with increasing $U_\infty$ as $\lambda\propto U^{-1}_\infty$.

\subsection{Droplet formation mechanism for spray in crossflow}\label{sec:sub-secondary breakup processes}
This section examines the RT wave-induced progressive droplet-generation event, the fragmentation of liquid clumps near and beyond the column breakup location ($x/D\geq10$, $y/D\geq15$), using PDIA images at $J=9.7$ (Fig.~\ref{fig:drop images}). The images, taken at $y/D=20$ (near the breakup location, Fig.~\ref{fig:breakup length along y}a), show that droplet formation proceeds in two stages. In Stage I ($x/D<30$), corrugated liquid clumps or ligaments fragment through hydrodynamic instabilities into relatively large, nearly spherical droplets. In Stage II ($x/D\geq30$), these droplets undergo aerodynamic secondary atomization.

\subsubsection{Stage I: Breakup of corrugated ligaments into spherical droplets}\label{sec:stage1}
At $M_\infty=0.2$ (first column of Fig.~\ref{fig:drop images}), Stage I is the bag breakup sequence already visible in the shadowgraphs (Fig.~\ref{fig:Fig1_primary breakup for M0.2}a), and PDIA images were therefore not acquired for $x/D<30$. Membrane rupture produces small droplets, rim breakup moderate-size droplets, and node breakup the largest droplets; this sequence has been explained through RT and Plateau--Rayleigh instabilities\cite{jackiw2021aerodynamic,jackiw2022prediction} and through turbulent cascade models\cite{rimbert2011crossover}. The droplet size then decreases with $x/D$ through secondary atomization.

At $M_\infty=0.5$ (second column), large corrugated ligaments are present at $x/D=10$ following column breakup. By $x/D=20$ they have fragmented into many non-spherical droplets, and by $x/D=30$ these have relaxed into nearly spherical droplets that subsequently undergo secondary atomization. At $M_\infty=0.7$ (third column), large liquid ligaments at $x/D=10$ break into non-spherical droplets by $x/D=20$ in the same manner, and the droplets at $x/D=30$ are nearly spherical and smaller. At $M_\infty=2.5$ the spray is too dense for PDIA imaging below $x/D=30$ (Fig.~\ref{fig:Fig2_primary breakup for M0.5}c), because the higher jet velocity required to maintain $J=9.7$ increases the liquid flow rate. Since catastrophic breakup is itself a progressive rather than an instantaneous process\cite{xiao2016large,rao2025secondary}, Stage I is expected to proceed as at $M_\infty=0.5$ and $0.7$, consistent with the droplets observed at $x/D=60$.

Droplet formation is thus governed mainly by instability-driven fragmentation of ligaments in Stage I\cite{sallam2004breakup,xiao2013large,li2016high} and by cascade-type aerodynamic breakup in Stage II\cite{rimbert2011crossover,wang2008similarity}.
\begin{figure*}
\includegraphics[width=0.8715\linewidth]{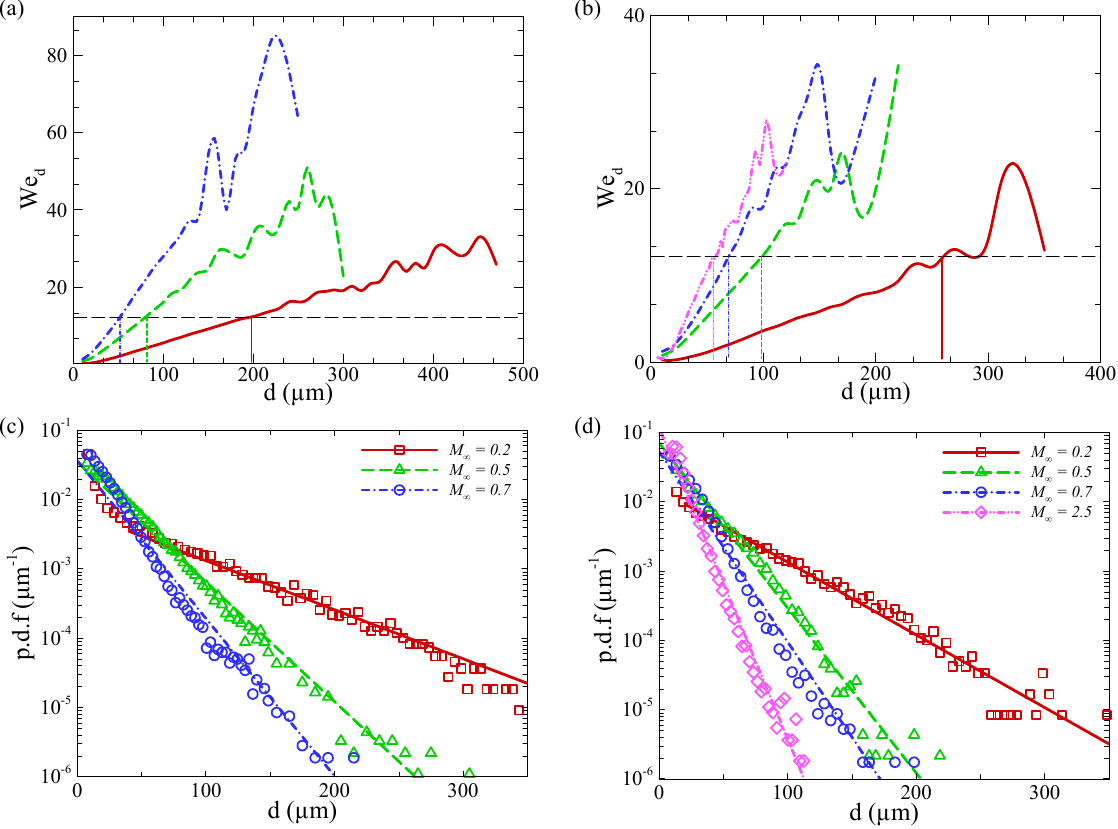}
\caption{Droplet size and the corresponding droplet Weber number $We_d$ considering the droplets from both shear-stripping and ligament breakup events at (a) $x/D=30$ and (b) $x/D=60$, respectively. Droplet size distribution (based on number count) variations with crossflow $M_\infty$ at (c) $x/D=30$ and (d) $x/D=60$, respectively, indicating a significant reduction in the large droplets with increasing $M_\infty$. Red, $M_\infty=0.2$; green, $M_\infty=0.5$; blue, $M_\infty=0.7$; magenta, $M_\infty=2.5$. The horizontal black line in (a) and (b) corresponds to $We_d=12$.}
\label{fig:drop size pdf and drop weber}
\end{figure*}
\subsubsection{Stage II: Secondary atomization of droplets}\label{sec:secondary atomization}
Droplets generated from both breakup events (shear stripping and ligament breakup) are considered, and their sizes are measured in the secondary atomization region at $x/D=30$ and $60$. About $10^5$ droplets are recorded for each case, except at $M_\infty=0.2$ (about $3\times10^4$). Secondary atomization is assessed using the droplet Weber number, $We_d=\rho_\infty (U_\infty-u_d)^2d/\sigma$, where $u_d$ is the droplet velocity, estimated from the particle tracking velocimetry, and $d$ is the droplet diameter. Droplets with $We_d<12$ are aerodynamically stable, whereas those with $We_d>12$ continue to break up\cite{hsiang1992near,pilch1987use}; the latter dominate for all $M_\infty$ cases (Fig.~\ref{fig:drop size pdf and drop weber}a,b). The stable fine droplets (Fig.~\ref{fig:drop size pdf and drop weber}a,b, below the horizontal line) are consistent with production by surface stripping of the column and the unstable large droplets with clump fragmentation, although $We_d$ indicates the stability of a droplet rather than its origin. A large fraction of droplets at $x/D=30$ and 60 have $We_d>12$ (Fig.~\ref{fig:drop size pdf and drop weber}a,b), confirming that secondary breakup is active from this location onward. 

The corresponding drop size PDFs (based on drop number count) at $x/D=30$ and $x/D=60$ are estimated and shown in Fig.~\ref{fig:drop size pdf and drop weber}c and d, respectively. The increase in $M_\infty$ (i.e., increase in $U_\infty$) affects the large-diameter ($d>50$ $\mu$m) tail of the size distribution more strongly than the fine droplets ($d\leq50$ $\mu$m), showing that the largest droplets shrink with increasing $M_\infty$ or $U_\infty$.  The strong decrease in large droplets with increasing $M_\infty$ is indicative of a decrease in $\lambda$ with $U_\infty$, a length scale that initiates large droplet production through ligament breakup near the column breakup location. Moreover, the fall-off of the large-diameter tail with $M_\infty$ can be captured by estimating the relative value of the exponent $\eta$, representing the size distribution shown in Fig.~\ref{fig:drop size pdf and drop weber}d as $p(d)\sim e^{-\eta d}$, and it is observed that $\eta$ increases about fivefold (from $\eta\sim0.021$ at $M_\infty=0.2$ to $\eta\sim 0.104$ at $M_\infty=2.5$), following the same trend of $\lambda\propto U^{-1}_\infty$. This indicates that the droplet size distribution depends on $\lambda$, as discussed in more detail later with reference to Figs.~\ref{fig:full spray mean dia and SMD} and \ref{fig:full spray drop size pdf}. 
\begin{figure*}
\includegraphics[width=0.9\linewidth]{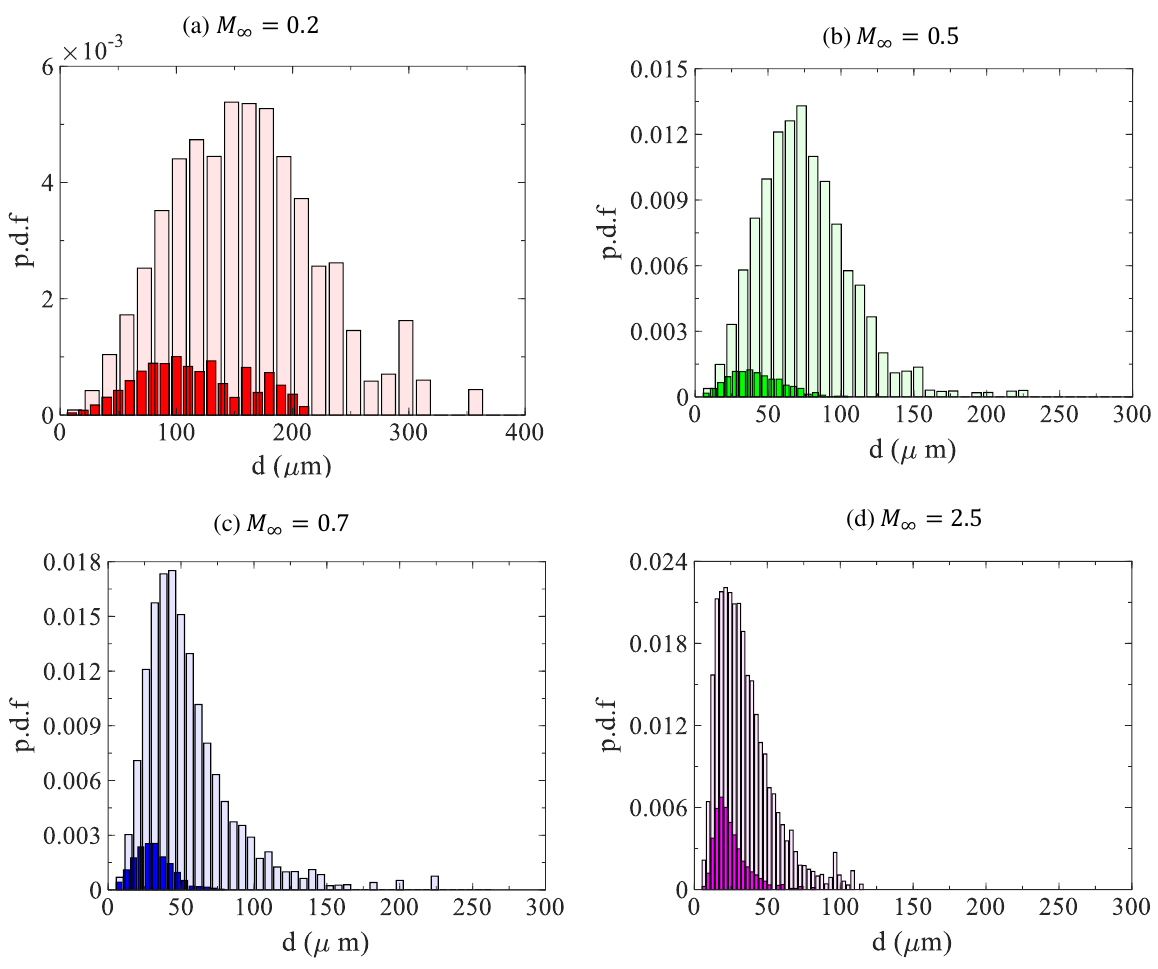}
\caption{The relative proportion of droplets contributing to the overall size distribution by shear-stripping (thick histogram) and ligament breakup (thin histogram) events for drop size measurements at $x/D=60$.}
\label{fig:shear and ligament drop size}
\end{figure*}

The relative contributions of the two breakup events (shear-stripping and column breakup) are obtained from volume-weighted drop size PDFs computed separately for each event and are shown in Fig.~\ref{fig:shear and ligament drop size}. The droplet size data below the column breakup location (within $y/D<15$) are considered for the shear-stripped event (except for $M_\infty=2.5$,  $y/D<10$), and $y/D\geq15$ is considered for the droplets of the column breakup event. This demarcation is consistent with the literature, which treats surface breakup and column breakup as distinct events\cite{behzad2016surface,li2016high}. The contribution from shear-stripped droplets (a tiny portion of downward-drifted droplets appears in the shear-stripping region) is observed to be less than 10\% of the overall size distribution (column breakup contribution is more than 90\%), and large droplets (by volume) from the column breakup event dominate the spray. The same is observed for drop size measurements at $x/D=30$. The fine droplets from the shear-stripped breakup are also expected to depend on $\lambda$ as they are generated by the shearing of RT wave crests at the lateral edges as identified in Sec.~\ref{sec:primary breakup morphology}.
\subsection{Droplet size and velocity characteristics}\label{sec:drop size and velocity}
\begin{figure*}
\includegraphics[width=\linewidth]{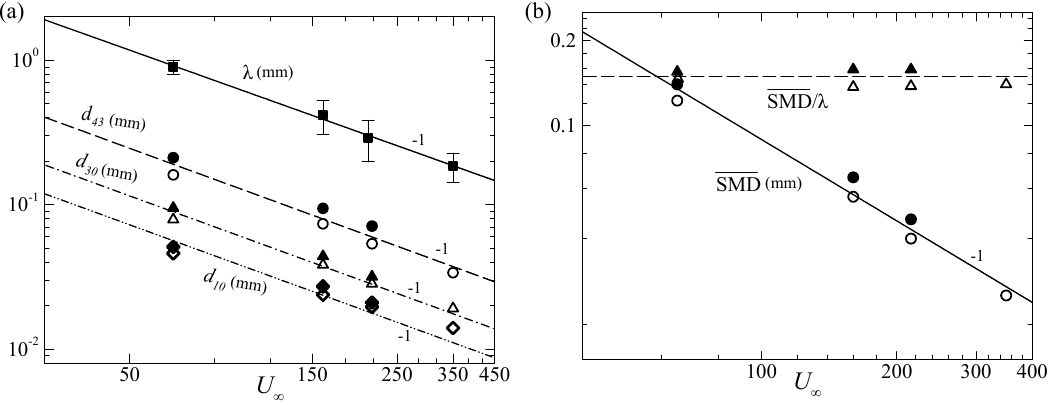}
\caption{(a) Surface wavelength $\lambda$, global volume-weighted mean droplet diameter $d_{43}$, volume mean diameter $d_{30}$, and arithmetic mean droplet diameter $d_{10}$ against $U_\infty$. (b) Global $\overline{SMD}$ and $\overline{SMD}/\lambda$ against $U_\infty$. Filled symbols, $x/D=30$; open symbols, $x/D=60$. For $M_\infty=2.5$, $U_\infty$ is the mean post-shock velocity of 350 m/s.}
\label{fig:full spray mean dia and SMD}
\end{figure*}
\begin{table*}
		\caption{Droplet mean size parameter variations with crossflow velocity at $x/D=30$ and 60.}
		\label{tab:drop size parameters}
        \begin{ruledtabular}
	\begin{tabular}{cccccccc}
		$U_\infty$ (m/s) & $\lambda/D$ & $x/D$ & $d_{10}$ ($\mu$m) & $d_{30}$ ($\mu$m) & $d_{43}$ ($\mu$m) & $\overline{SMD}$ ($\mu$m) & $\overline{SMD}/\lambda$\\
		\hline
		65  & 0.9$\pm0.1$ & 30& 50.8 & 94.8& 211.4 & 140 & 0.16\\
        
          & & 60 & 46 & 78.8 & 160.7 & 122.7 & 0.14\\
        
		160  & 0.4$\pm0.11$ & 30 & 27.2 & 43.9 & 94.3 & 65.8 & 0.16\\

        & & 60 & 23.8 & 38.3 &73.7 & 56.2 & 0.14\\
        
		215 &  0.285$\pm0.09$ & 30 & 21& 31.7 & 71 & 46.8 & 0.16\\

         & & 60 & 19.6 & 28.3 & 53.6 & 40 & 0.14\\
        
		350 & 0.185$\pm0.04$ & 60 & 14 & 19.1 & 33.8 & 25.2 & 0.14\\
	\end{tabular}
    \end{ruledtabular}
\end{table*}
\subsubsection{Global spray characteristics: Influence of crossflow velocity}\label{sec:global spray}
Global spray statistics are obtained at each streamwise location by pooling all droplets measured at transverse stations (from both breakup events), spaced $5D$ apart from the wall to the spray edge. The dependence of droplet size on $\lambda$, indicated by the exponential fall-off in Figs.~\ref{fig:drop size pdf and drop weber}c and d, is now examined quantitatively. 

Since the spray is dominated by large droplets, the volume-weighted mean diameter $d_{43}=\sum_{i=1}^Nd^4_i/\sum_{i=1}^Nd^3_i$, the volume mean diameter $d_{30}=\sqrt{\sum_{i=1}^Nd^3_i/N}$, and the arithmetic mean diameter, $d_{10}=\sum_{i=1}^Nd_i/N$ are estimated, and their variation with the crossflow velocity, $U_\infty$ is shown in Fig.~\ref{fig:full spray mean dia and SMD}. The drop size parameters are observed to decrease approximately as $(d_{43}, d_{30}, d_{10})\propto U_\infty^{-1}$ (Fig.~\ref{fig:full spray mean dia and SMD}a). The wavelength $\lambda$ follows the same dependence, $\lambda\propto U_\infty^{-1}$, consistent with $\lambda\propto We_{eff}^{-1/2}$ (Fig.~\ref{fig:wavelenth}) and with the measurements of Marmottant \& Villermaux\cite{marmottant2004spray} (($\lambda, d_{30}, d_{10})\propto U_\infty^{-1}$), Rimbert \& Castanet\cite{rimbert2011crossover} ($\lambda\propto U_\infty^{-1}$) and Varga et al.\cite{varga2003initial} ($\lambda\propto U_\infty^{-1.25}$), in which $\lambda$ is the integral scale governing atomization. In those coaxial jets, however, the initial destabilization is of Kelvin--Helmholtz type.

Further, the global Sauter mean diameter is estimated as
\begin{equation}\label{eq:SMD definition}
	\overline{SMD} = \frac{\sum_{i=1}^m n_i d_i^3}{\sum_{i=1}^m n_i d_i^2},
\end{equation}
where $n_i$ is the number of droplets in size class $i$ of diameter $d_i$ and $m$ is the number of classes. Figure~\ref{fig:full spray mean dia and SMD}(b) shows that the global Sauter mean diameter $\overline{SMD}$ decreases from 140 to 25.2 $\mu$m over the same $U_\infty$ range, also approximately as $U_\infty^{-1}$. Normalized by $\lambda$, these data collapse to $\overline{SMD}/\lambda\approx0.16$ at $x/D=30$ and $0.14$ at $x/D=60$ for all cases (Table~\ref{tab:drop size parameters}), the small decrease reflecting secondary atomization between the two stations. This ratio is lower than the value of 0.18--0.2 reported by Varga et al.\cite{varga2003initial} for coaxial jets, a difference that may reflect the liquid properties and injection configuration. The collapse shows that the downstream droplet size is set by the initial breakup length scale of the jet, $\lambda$, consistent with the breakup description of Sec.~\ref{sec:primary breakup morphology}. All the droplet mean diameter characteristics are presented in Table~\ref{tab:drop size parameters}.

\begin{figure*}
\includegraphics[width=\linewidth]{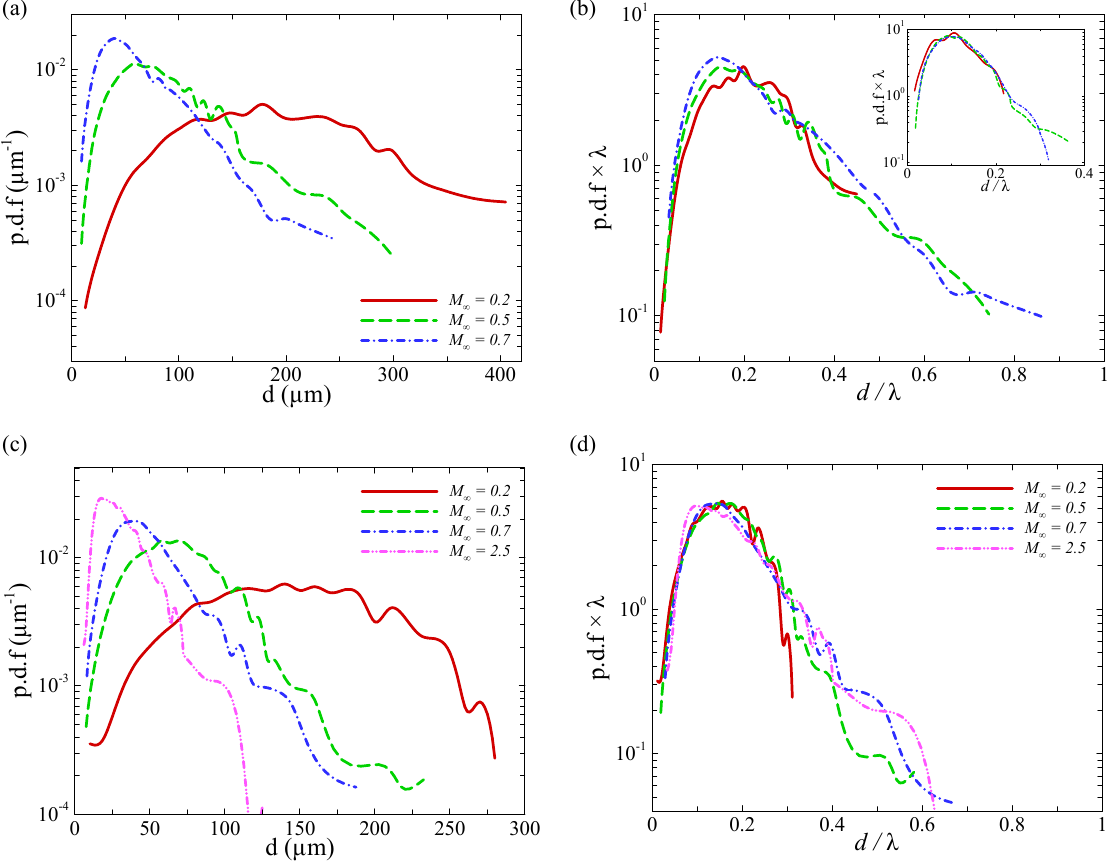}
\caption{Global droplet size PDFs (based on drop volume) at (a) $x/D=30$ and (c) $x/D=60$, and the same PDFs scaled by $\lambda$ in (b) and (d). The inset of (b) shows the collapse in droplet size PDFs of shear-stripping droplets alone ($y/D<15$) at $x/D=30$.}
\label{fig:full spray drop size pdf}
\end{figure*}

\subsubsection{Global spray droplet size distribution}\label{sec:drop size distribution}
The combined breakup events size PDFs (based on droplet volume) at $x/D=30$ and 60 (Fig.~\ref{fig:full spray drop size pdf}a,c) narrow and shift towards smaller sizes with increasing $M_\infty$, mainly through the fall-off of large droplets as seen earlier in Fig.~\ref{fig:drop size pdf and drop weber}c and d. Scaled by $\lambda$ for each case, the PDFs nearly collapse (Fig.~\ref{fig:full spray drop size pdf}b,d), showing that the entire droplet size distribution, and not only its mean diameters (Fig.~\ref{fig:full spray mean dia and SMD}), is set by the initial breakup length scale of the jet. The collapsed PDFs peak near $d/\lambda\approx0.12$ (with little variation at $M_\infty=0.2$ in Fig.~\ref{fig:full spray drop size pdf}b), slightly below the corresponding $\overline{SMD}/\lambda$ values of 0.14--0.16.

The most probable diameter (the PDF peak in Fig.~\ref{fig:full spray drop size pdf}a,c) varies approximately as $U_\infty^{-1}$. Marmottant \& Villermaux\cite{marmottant2004spray} found the mean ligament size ($\langle d\rangle$) and thickness $\xi_b$ to vary as $U_\infty^{-1}$ and $U_\infty^{-1.5}$, respectively. Since the droplets at $x/D=30$ have just formed from ligaments (Stage I, Fig.~\ref{fig:drop images}), the most probable diameter of the present study measurements is considered to be equivalent to $\langle d\rangle$ and is taken as a measure of ligament size.

\begin{figure*}
\includegraphics[width=\linewidth]{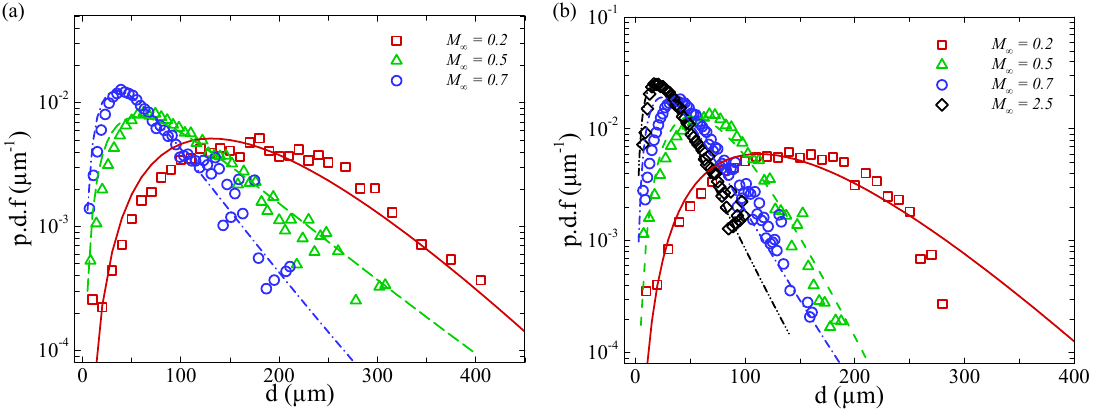}
\caption{Measured global droplet size PDFs (symbols) compared with the compound gamma distribution, Eq.~(\ref{eq:gamma distribution}), with $m=3$ and $n=4$ (lines), at (a) $x/D=30$ and (b) $x/D=60$.}
\label{fig:full spray gamma pdf}
\end{figure*}
Ligament-mediated breakup produces droplet sizes following a gamma distribution\cite{marmottant2004spray,villermaux2007fragmentation}, and a population of ligaments of varying thickness yields the compound gamma distribution\cite{kooij2018determines}
\begin{equation}\label{eq:gamma distribution}
p(d/\langle d\rangle)=
\frac{2(mn)^{\frac{m+n}{2}}\left[d/\langle d\rangle \right]^{\frac{m+n}{2}-1}}{\Gamma(m)\Gamma(n)}\, K_{m-n}\left (2\sqrt{mn\left(d/\langle d\rangle\right)}\right),
\end{equation}
where $\Gamma$ is the gamma function, $K_{m-n}$ is the modified Bessel function of the second kind of order $m-n$, and $m$ and $n$ characterize the spread of ligament sizes and the ligament corrugation, respectively. The gamma distribution has a power-law small-size tail and an exponentially decaying large-size tail, which is well suited to represent fine droplets from shear stripping and large droplets from ligament breakup. With $d$ scaled by $\langle d\rangle$ for each case and $m=3$, $n=4$ held fixed, Eq.~(\ref{eq:gamma distribution}) represents the measured PDFs at both $x/D=30$ and 60 for all $M_\infty$ (Fig.~\ref{fig:full spray gamma pdf}). This agreement supports ligament-mediated fragmentation as the origin of the droplet population, with the crossflow velocity entering only through the ligament scale $\langle d\rangle$.

\begin{figure*}
\includegraphics[width=\linewidth]{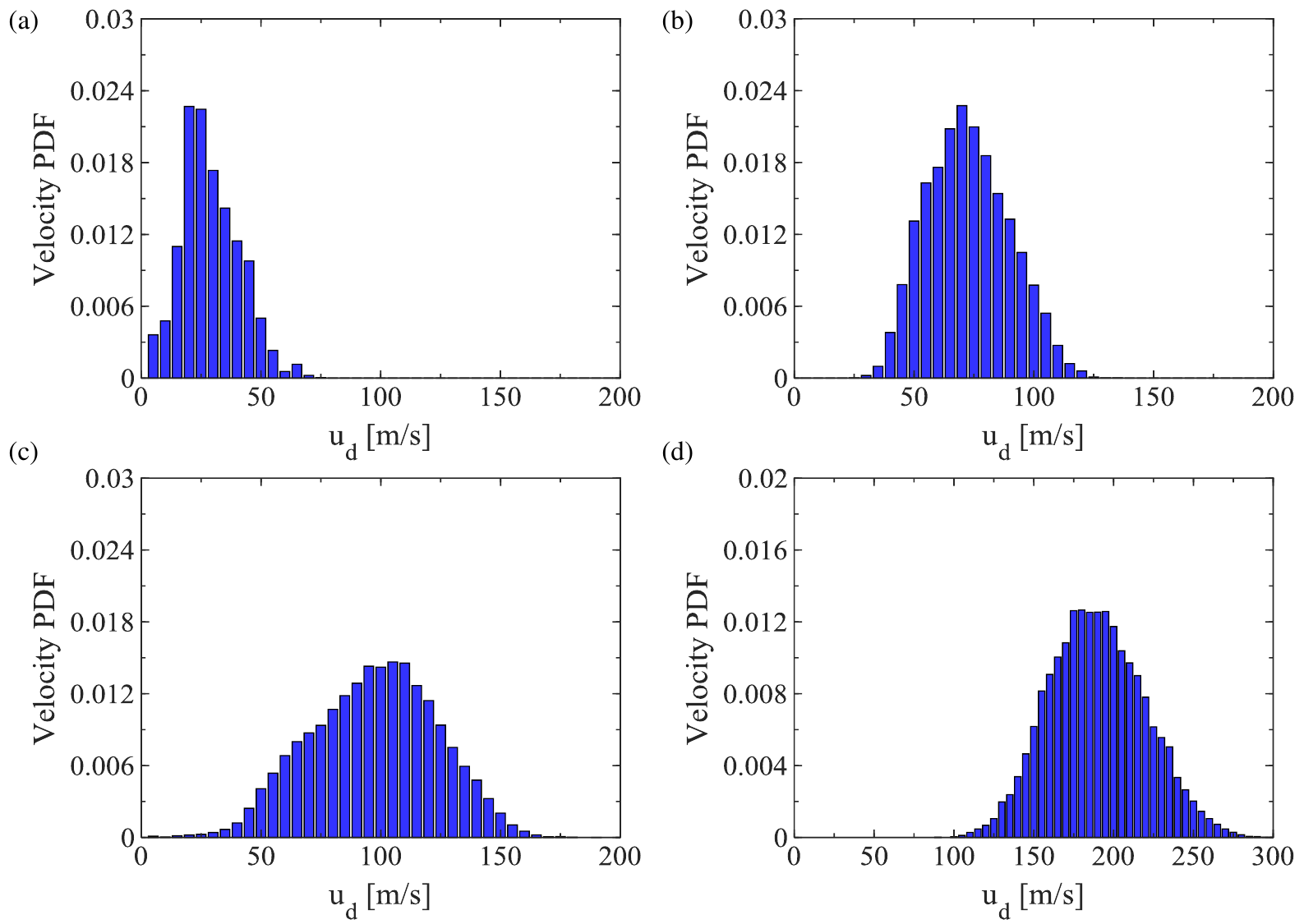}
\caption{Global droplet streamwise velocity PDFs for (a) $M_\infty=0.2$, (b) $M_\infty=0.5$ and (c) $M_\infty=0.7$ at $x/D=30$, and (d) $M_\infty=2.5$ at $x/D=60$.}
\label{fig:drop velocity compare}
\end{figure*}
\subsubsection{Droplet velocity distribution}\label{sec:drop velocity distribution}
Droplet streamwise velocities from particle tracking velocimetry (PTV) are shown in Fig.~\ref{fig:drop velocity compare} at $x/D=30$ for the subsonic cases and at $x/D=60$ for $M_\infty=2.5$. The velocities increase with $M_\infty$: $u_d$ ranges over 5--60 m/s at $M_\infty=0.2$, 25--120 m/s at $M_\infty=0.5$, 20--165 m/s at $M_\infty=0.7$ and 100--270 m/s at $M_\infty=2.5$, the last being consistent with Johnson et al.\cite{johnson2024digital} at $M_\infty=1.71$ and $U_\infty=660$ m/s. The mean velocities are 25, 72 and 105 m/s for $M_\infty=0.2$, $0.5$ and $0.7$, and 175 m/s for $M_\infty=2.5$ at $x/D=60$. For the subsonic cases, the mean droplet velocity thus reaches about 38--49\% of $U_\infty$ at $x/D=30$, well below the 70--88\% reported by Wu et al.\cite{wu1998spray} at $x/D\geq200$, where secondary atomization is complete and the droplets approach the free-stream velocity.

\subsubsection{Scaling of the mean droplet velocity}
\begin{figure}
\includegraphics[width=\linewidth]{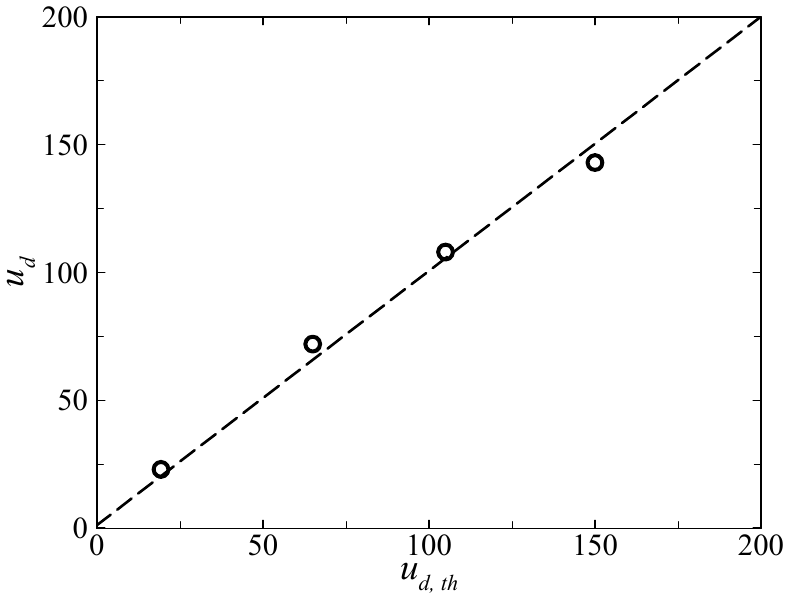}
\caption{Measured mean droplet velocity (Fig.~\ref{fig:drop velocity compare}) against the scaling of Eq.~(\ref{eq:ud final}) for each $M_\infty$. The $M_\infty=2.5$ point corresponds to measurements at $x/D=60$. The dashed line indicates $u_d=u_{d,th}$.}
\label{fig:ud theory}
\end{figure}

A droplet of representative diameter $d_m$, initially at rest and accelerated by drag at relative velocity $u$, satisfies\cite{hsiang1993drop,liu1997analysis}
\begin{equation}\label{eq:drop velocity force balance}
    \rho_d \frac{\pi d_m^3}{6}\frac{du}{dt} = \frac{C_D \rho_\infty {u}^2}{2} \frac{\pi d_m^2}{4},
\end{equation}
where $\rho_d=\rho_j$. Integrating from $u=U_\infty$ at $t=0$ to $u=U_\infty-u_{d,th}$ at time $t$\cite{hsiang1993drop},
\begin{equation}\label{eq:u_d equation}
    \frac{u_{d, th}}{U_\infty-u_{d, th}} = \frac{3C_D \rho_\infty {U_\infty}}{4\rho_d d_m}t.
\end{equation}
We now introduce the jet scales: $d_m\approx0.12\lambda$ from Sec.~\ref{sec:drop size distribution}, $t\approx t^\star$ from Eq.~(\ref{eq:breakup time characteristic})\cite{hsiang1993drop}, and the measured ratio $u_d/U_\infty\approx0.4$ on the left-hand side. This gives
\begin{equation}\label{eq:ud final}
        u_{d, th} = 3.75\, \frac{C_D \rho_\infty {U_\infty}^2}{\rho_d (\lambda/t^\star)} = 3.75\, C_D\, U_\infty \left(\frac{\rho_\infty}{\rho_j}\right)^{1/2} \frac{D}{\lambda}.
\end{equation}
Because the measured velocity ratio is used to fix the prefactor, Eq.~(\ref{eq:ud final}) is a scaling relation rather than an independent prediction; what it tests is whether the dependence on $\lambda$ and $t^\star$ captures the variation across cases. Figure~\ref{fig:ud theory} shows that it does for the subsonic cases at $x/D=30$. The $M_\infty=2.5$ point, measured at $x/D=60$, is also consistent with the scaling.

\section{Conclusions}\label{sec:conclusions}
The breakup and atomization of a water jet injected into crossflows of $M_\infty = 0.2$, 0.5, 0.7 and 2.5 ($U_\infty = 65$--580~m/s) were investigated at a fixed momentum flux ratio $J = 9.7$, with the liquid and injector unchanged. Varying the crossflow velocity alone takes the jet through bag breakup at $M_\infty = 0.2$, shear breakup at $M_\infty = 0.5$ and 0.7, and catastrophic breakup at $M_\infty = 2.5$. At $M_\infty = 0.2$, droplets form only through bag fragmentation, which, unlike drop breakup, is distributed along the jet rather than in time. For $M_\infty \geq 0.5$, fine droplets are stripped from the RT wave crests at the lateral edges of the column, while large droplets, which carry more than 90\% of the liquid volume, form from clumps detached at column breakup. The column breakup location remains at $\overline{x_b}/D \approx 8.5$, equivalent to $t_b/t^\star \approx 5$, over the whole range of $M_\infty$.

Microscopic imaging shows that droplet formation downstream of column breakup proceeds in two stages. In Stage I ($x/D < 30$), corrugated clumps fragment through ligament-mediated breakup into large, nearly spherical droplets. In Stage II ($x/D \geq 30$), droplets with $We_d > 12$ undergo secondary atomization, which reduces the large-diameter tail of the size distribution more strongly as $U_\infty$ increases.

The windward surface wavelength follows $\lambda/D \propto We_{\mathrm{eff}}^{-1/2}$ in all cases once the post-shock velocity is used at $M_\infty = 2.5$, consistent with crossflow-driven RT instability rather than Kelvin--Helmholtz instability. The droplet statistics inherit this scale. The mean diameters $d_{10}$, $d_{30}$ and $d_{43}$ and the global $\overline{SMD}$ decrease approximately as $U_\infty^{-1}$, the $\overline{SMD}$ falling from 140 to 25~$\mu$m, while $\overline{SMD}/\lambda$ remains between 0.14 and 0.16. The entire droplet size distribution collapses when scaled by $\lambda$, with a common peak near $d/\lambda \approx 0.12$, and is described by a compound gamma distribution with fixed parameters ($m = 3$, $n = 4$), consistent with ligament-mediated fragmentation. A drag-based scaling using $\lambda$ and $t^\star$, with its prefactor fixed by the measured velocity ratio, captures the variation in mean droplet velocity across the subsonic cases at $x/D = 30$.

Droplet size in a liquid jet in crossflow is therefore set by the RT wavelength at injection across all breakup regimes, in contrast to coaxial atomizers, where the governing scale arises from a Kelvin--Helmholtz instability\cite{marmottant2004spray,varga2003initial}. The numerical value of $\overline{SMD}/\lambda$ may depend on the downstream distance and the injector configuration. However, given the close collapse of the size distributions with $\lambda$, a reference data set for a given configuration would allow the droplet size distribution to be estimated at other operating conditions from $\lambda$ alone, which could be useful in high-speed propulsion applications.

\begin{acknowledgments}
We sincerely acknowledge Mr. Jaiprakash Anand for his help in implementing the methodology. The authors acknowledge the use of AI-based tools (e.g.
Grammarly, ChatGPT, Claude) strictly limited to spelling, grammar correction, and paraphrasing; all methodology details, technical content,
analyses, and conclusions of the study are the authors’ own.
\end{acknowledgments}

\section*{Data Availability Statement}
The data that support the findings of this study are available from the corresponding author upon reasonable request.

\appendix
\begin{figure*}
\includegraphics[width=0.9\linewidth]{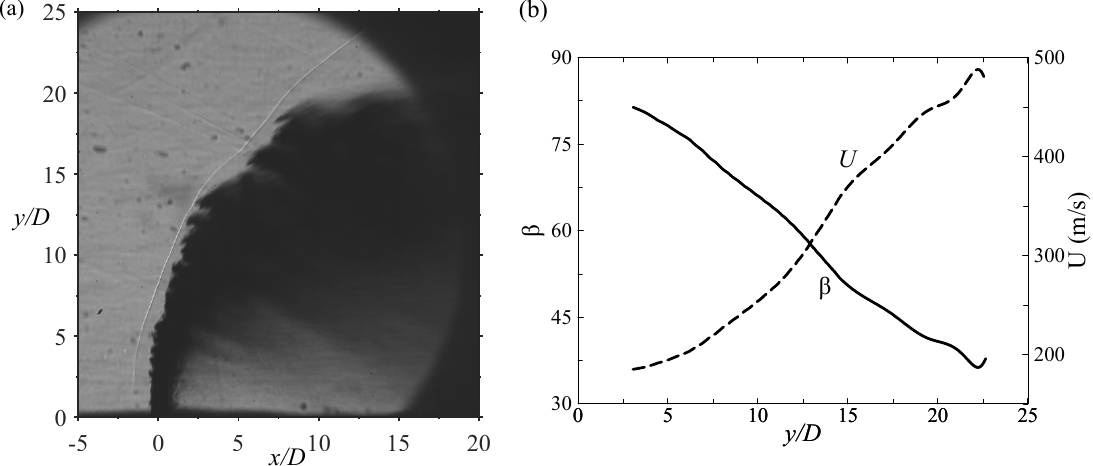}
\caption{(a) Instantaneous high-speed shadowgraph of the bow shock for the jet in a crossflow of $M_\infty=2.5$ ($U_\infty=580$ m/s) at $J = 9.7$; the dark region is the spray and the thin bright line upstream of it is the bow shock. (b) Local slope $\beta$ of the mean bow shock and the corresponding post-shock streamwise velocity $U$ against $y/D$.}
\label{fig:shock beta}
\end{figure*}

\section{Effective Weber number}\label{sec:append effective weber}
The effective Weber number, $We_{eff}$, is based on the post-shock velocity and density; at $M_\infty=2.5$ a bow shock forms upstream of the jet (Fig.~\ref{fig:shock beta}a), and the velocity experienced by the jet is lower than $U_\infty$. To estimate the post-shock velocity, the shock is imaged by high-speed shadowgraphy with collimated illumination, and the mean shock trajectory is obtained from 1000 instantaneous images. Its local slope is estimated as
\begin{equation}\label{eq:beta}
    \beta = \tan^{-1}\left( \frac{\Delta y}{\Delta x}\right)_{\Delta x\rightarrow 0},
\end{equation}
and the local post-shock streamwise velocity from the oblique shock relations,
\begin{equation}\label{eq: local velocity downstream of bow shock}
\left. \begin{array}{l}
\displaystyle

U(y) = \frac{U_\infty \sin\beta \tan(\beta-\theta)\cos\theta}{\tan\beta\sin(\beta-\theta)}, \\[16pt]
\displaystyle
\theta = \tan^{-1}\left[2\cot\beta\frac{M_\infty^2\sin^2\beta-1}{M_\infty^2(\gamma+\cos2\beta)+2}\right],
\end{array} \right\}
\end{equation}
where $\theta$ is the flow deflection angle. The post-shock density is given by
\begin{equation}\label{eq: local density downstream of bow shock}
\left. \begin{array}{l}

\displaystyle
\rho(y) = \rho_\infty\left[\frac{(\gamma+1)M_\infty^2\sin^2\beta}{(\gamma-1)M_\infty^2\sin^2\beta+2}\right],
\end{array} \right\}
\end{equation}
The $\beta$ and $U$ variations along the shock trajectory are shown in Fig.~\ref{fig:shock beta}, and averaging $U(y)$ and $\rho(y)$ along the shock (Fig.~\ref{fig:shock beta}b) gives mean post-shock $U_{eff}\sim\overline{U}\approx350$ m/s and $\rho_{eff}\sim\overline{\rho}\approx 1.01$ kg/m$^3$, which are taken as the effective post-shock flow properties and are used to evaluate $We_{eff}=\rho_{eff}U^2_{eff}D/\sigma$ for $M_\infty=2.5$.


\providecommand{\noopsort}[1]{}\providecommand{\singleletter}[1]{#1}%

\end{document}